\documentclass[conference]{IEEEtran}

\usepackage[T1]{fontenc}
\usepackage{amsmath}
\usepackage{amssymb}
\usepackage{array}
\usepackage{booktabs}
\usepackage{cite}
\usepackage{microtype}
\usepackage{graphicx}
\usepackage{multirow}
\usepackage{url}
\usepackage{xcolor}
\usepackage[hidelinks,breaklinks=true]{hyperref}
\usepackage{tikz}
\usetikzlibrary{arrows.meta,positioning,fit}
\newtheorem{proposition}{Proposition}
\newcolumntype{L}[1]{>{\raggedright\arraybackslash}p{#1}}

\AddToHook{shipout/foreground}{\ifnum\value{page}=1
  \put(0.5\paperwidth,-0.965\paperheight){\makebox(0,0){\parbox{7.1in}{\centering
  \fontsize{7}{8}\selectfont
  \copyright~2026 IEEE.  Personal use of this material is permitted.  Permission
  from IEEE must be obtained for all other uses, in any current or future media,
  including reprinting/republishing this material for advertising or promotional
  purposes, creating new collective works, for resale or redistribution to servers
  or lists, or reuse of any copyrighted component of this work in other works.
  DOI: 10.1109/ICA71044.2026.00013}}}%
  \fi}

\title{Grant Once, Revoke Everywhere: Cross-Application\\
AI Agent Authorization via On-Chain Credentials}

\author{\IEEEauthorblockN{Ko Fujimura}
\IEEEauthorblockA{Faculty of Social Information Studies, Otsuma Women's University, Tokyo, Japan\\
fujimura@otsuma.ac.jp}}

\hypersetup{pdftitle={Grant Once, Revoke Everywhere: Cross-Application AI Agent Authorization via On-Chain Credentials},pdfauthor={Ko Fujimura}}

\begin{document}
\maketitle

\begin{abstract}
A human who delegates work to an autonomous agent must be able to grant,
inspect, time-bound and unilaterally revoke its authority across every tool
it may touch: Model Context Protocol (MCP) servers, web APIs, smart
contracts.  Where authorization is administered application by application, each keeps
its own subject--role list and revocation path, so one delegation is
administered repeatedly and a stale copy outlives the principal's intent.  We present an architecture in
which role membership is ownership of an independently issued,
non-transferable token credential.  A protected target declares only which
token types satisfy each local role; enforcement stays local, and a
shared ledger is the one authorization state every target reads.  We instantiate it with a gateway that wraps
unmodified MCP servers and keeps their credentials from the agent, a role
service, a wallet-authenticated web API and conformant contracts.
A principal issues its own agent's token and revokes it by burning it, which
needs no cooperation from the agent.  A token can also carry an expiry, after
which every target denies it with no further transaction.  We
evaluate reuse across enforcement points and organizations, administration
cost, latency, propagation, faults and attacks, and a real coding agent whose
authority is revoked and expired mid-task.  The gateway adds 1.5\,ms median per call locally and
46\,ms on a public testnet, a burn takes effect at the first admission whose read
includes it, and no denied call reached an upstream server in any
fault scenario or agent trial.
\end{abstract}


\section{Introduction}

An autonomous agent rarely acts inside one security domain: during a single
task it may call a local file tool, a remote model endpoint, an
organizational API and a smart contract.  Its principal, the human on whose
behalf it acts, needs the same answers across all of them: what is this agent
allowed to do, until when, and how do I stop it now?  Each application
commonly answers them with its own user--role table and revocation path, so
an equivalent qualification is granted once per application, its issuer must
coordinate with every provider whenever it changes, and a copy left
unupdated keeps the agent authorized after the principal or issuer meant to
stop it.

Recent agent-security systems constrain individual tool invocations using
declarative policies~\cite{shi2025progent,uchibeke2026oap}, mandatory access
control~\cite{ji2026seagent}, intent certificates~\cite{zhu2026igac}, or
task--tool semantic checks~\cite{elhelou2026casa}.
They decide whether a particular call with particular arguments is
acceptable and assume that an identity, credential, and role-membership
lifecycle already exists beneath them.  OAuth~2.0~\cite{rfc6749} and OpenID
Connect~\cite{oidccore} supply it for web resources, and authenticated
delegation~\cite{south2025authenticateddelegation} for agents, scoped to one
authorization server and its resource ecosystem.

Sharing that state is not the hard part, since one registry contract can
hold memberships for many targets.  This paper asks a sharper question:
\emph{can a target accept a credential that another organization already
issues, with no administrator common to the two, and still decide for itself
what that credential is worth?}  We answer yes.
Role membership becomes ownership of an independently issued,
non-transferable ERC-721 or ERC-1155 token, which the ERC-7303
draft~\cite{fujimura2023erc7303} calls a \emph{control token} and which we
write simply as a \emph{token}.  It is not a bearer token and is never
presented: a target reads whether the subject's account holds one.  A target
stores only a binding from each local role to the token types it accepts,
and an issuer-side revocation is observed by every target without
synchronizing per-application membership databases.  A ledger is not the contribution; prior work encodes
policies and capability tokens on blockchains~\cite{xu2018blendcac,gan2020tbac}.
The contribution is the separation of (i) reusable, independently
administered tokens, (ii) target-local role-to-token bindings, and
(iii) heterogeneous enforcement points, connected by a machine-readable
interface so that one generic administration client operates across
compliant targets without any application-specific backend.

The token layer decides \emph{who may use a class of tools};
invocation-level engines decide \emph{whether this call is acceptable}.
The two compose.  We contribute (i)~a delegation architecture for
tool-using agents with unilateral revocation and transaction-free expiry,
and a proposition stating when token reuse reduces administration state;
(ii)~an instantiation for unmodified MCP servers, a web API and contracts; and (iii)~an evaluation across enforcement points
and organizations.

\section{Model and Requirements}

\subsection{Externalizing User--Role Assignment}

Let $U$ be subjects, $R_a$ the roles local to application $a$, $P_a$ its
permissions, and $C$ token types.  Conventional RBAC maintains a
user--role relation $UA_a \subseteq U \times R_a$ and a permission--role
relation $PA_a \subseteq P_a \times R_a$ inside each
application~\cite{sandhu1996rbac,ferraiolo2001nistrbac}.  A \emph{token type}
$c\in C$ is either an ERC-721 contract, held when the subject owns any token
of it, or an ERC-1155 contract and token identifier, held when the subject's
balance of it is positive.  Our architecture leaves $PA_a$ local but
replaces $UA_a$ with a target binding $B_a\subseteq R_a\times C$ and a token
holding $H\subseteq U\times C$; subject $u$ holds role $r$ at target $a$ when
\begin{equation}
  \operatorname{hasRole}_a(u,r) \iff
  \exists c \in C : (r,c)\in B_a \land (u,c)\in H .
  \label{eq:role}
\end{equation}
Token types bound to one role have OR semantics; an action may
require several roles, giving AND composition.

\begin{proposition}\label{prop:state}
Let $N$ subjects hold one independently administered qualification that $A$
targets in $K$ domains with no common administrator, $1\le K\le A$, accept.  For
every target to admit exactly the holders, (a)~application-local RBAC stores
$AN$ user--role pairs in $A$ stores, (b)~a role registry per domain $KN$
memberships in $K$ stores, and (c)~externalized assignment $N$ holdings in
the issuer's contract and one binding per target.  Revoking a subject takes
$A$, $K$ and one operation, the last with no target operation, and a target
added later $1+N$, one or $1+N$ (existing or new domain), and one.
\end{proposition}

\begin{IEEEproof}[Proof sketch]
Target $a$ admits $u$ exactly as its store says: $UA_a$ is
written only through $a$, a registry only by its domain, and $H$ only by the
issuer, read by every target (\ref{eq:role}).
\end{IEEEproof}

With $K=1$ a registry costs what tokens cost (Section~\ref{sec:rq2}); they
separate only across domains, this paper's setting.

\subsection{Requirements}

Five requirements define a reusable authorization control plane:
\textbf{R1, issuer--target separation}, issuer and resource provider may be
different organizations; \textbf{R2, reuse}, one token type
may satisfy roles at many targets; \textbf{R3, generic
administration}, grants and revocations use standard operations, not
target-specific APIs; \textbf{R4, discoverability}, given a role
identifier a consumer can learn the acceptable tokens and the target's own
verdict; \textbf{R5, local enforcement}, compromising or
bypassing an administration client must not change what a target enforces.
Delegation to agents adds \textbf{R6, unilateral revocation}, the issuer,
for a delegation token the principal itself (Section~\ref{sec:twokinds}), can
revoke without the cooperation of a possibly compromised holder, and
\textbf{R7, temporal bounding}, a grant can expire without the principal
returning online.

None of these requirements is new to access control; agents make them
binding at once.  An agent presents no credential of its own: the service
credential stays in the enforcement point, and in our case study the signing
key sits in a tool process's environment with built-in tools disabled, so the
model's context holds nothing to steal or replay.  Injected instructions can
mislead the holder (R6), the principal is usually absent (R7), one task
crosses domains with no common administrator (R1, R2), and a denied agent can
ask its principal if the denial says what is missing (R4).  Excessive agency
ranks third among the 2026 risks of LLM applications~\cite{owasp2026llm}.

\section{Architecture}

\begin{figure}[t]
\centering
\begin{tikzpicture}[
  box/.style={draw, rounded corners, align=center, inner sep=1pt,
              minimum height=8mm, font=\footnotesize},
  actor/.style={box, fill=orange!9},
  pep/.style={box, fill=green!8},
  res/.style={box, fill=gray!6},
  state/.style={box, text width=\columnwidth-2.4pt, fill=blue!7},
  band/.style={font=\footnotesize\bfseries, anchor=south west, inner sep=0pt},
  arr/.style={-{Latex[length=1.6mm]}, thick},
  lab/.style={font=\footnotesize, align=center, inner sep=1pt}
]
\node[actor, text width=54pt, anchor=west] (agent) at (0,0)
  {Agent (subject)\\holds the\\delegation token};
\node[res, text width=57.5pt, anchor=east] (rsc) at (\columnwidth,0)
  {Protected\\resource\\(wrapped server\\or upstream API)};
\path (agent.east) -- coordinate (mid) (rsc.west);
\node[pep, text width=55.5pt] (pep) at (mid)
  {Enforcement\\point (PEP),\\holds the service\\credential};
\node[band] at ([yshift=1mm]agent.north west |- pep.north) {Enforcement (run time)};
\node[state, anchor=south] (ledger) at ([yshift=6mm]pep.north -| 0.5\columnwidth,0)
  {Shared state and decision (PIP/PDP): role tokens\\(mint / burn / expire),
  target bindings (role $\rightarrow$ token types), \texttt{hasRole}};
\node[box, text width=61pt, anchor=south] (dashboard) at ([yshift=5.5mm]ledger.north -| pep)
  {Generic dashboard\\PAP, no backend};
\node[actor, text width=55pt, anchor=west] (principal) at (agent.west |- dashboard)
  {Human principal\\or token issuer};
\node[band] at ([yshift=1mm]principal.north west) {Administration (issue time)};

\draw[arr] (principal) -- node[above,lab]{signs} (dashboard);
\draw[arr] ([xshift=5mm]dashboard.south) -- node[right,lab,xshift=2pt]{grant / revoke / expire} ([xshift=5mm]dashboard.south |- ledger.north);
\draw[arr,dashed] ([xshift=-5mm]dashboard.south |- ledger.north) -- node[left,lab,xshift=-2pt]{discover} ([xshift=-5mm]dashboard.south);
\draw[arr] (ledger.south -| pep) -- node[right,lab,xshift=2pt]{verdict, pinned to one block} (pep);
\draw[arr] (agent) -- node[above,lab,yshift=2pt]{invoke} (pep);
\draw[arr] (pep) -- node[above,lab,yshift=2pt]{forward\\if allowed} (rsc);
\end{tikzpicture}
\caption{Architecture.}
\label{fig:architecture}
\end{figure}
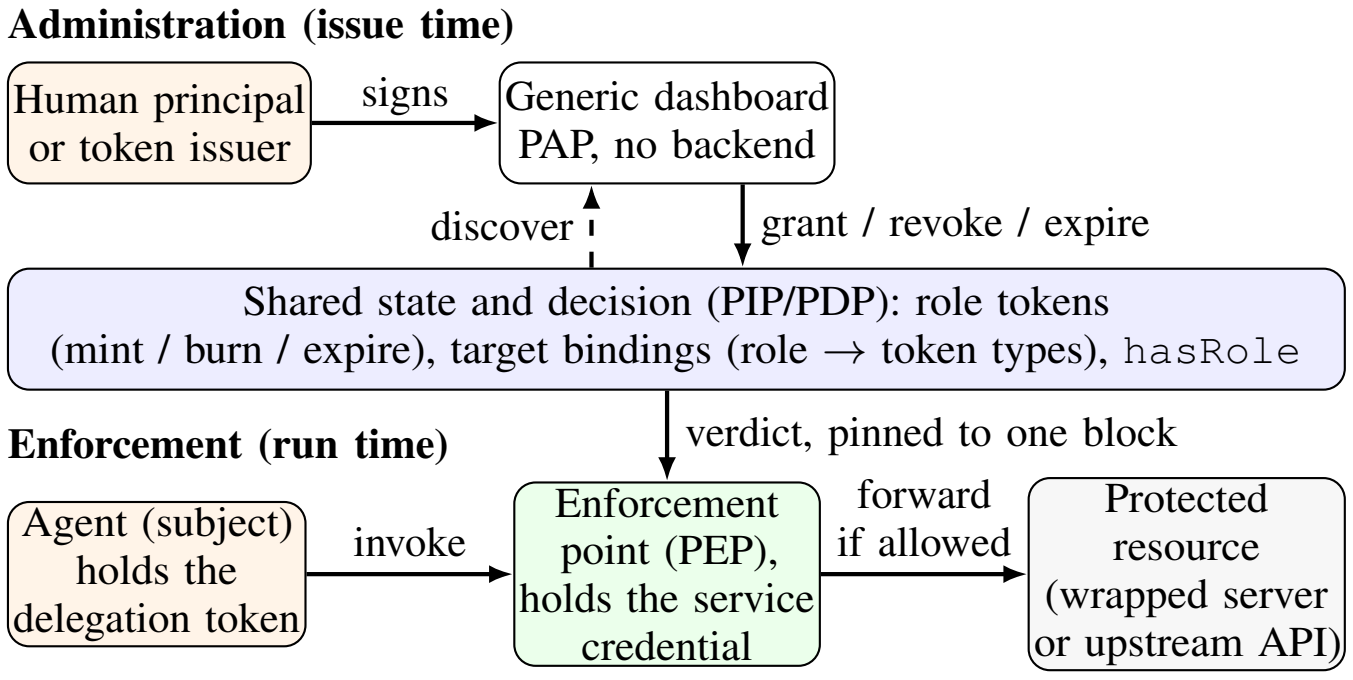

Fig.~\ref{fig:architecture} separates administration, authorization state,
discovery and decision, and enforcement, using the policy administration
point (PAP), policy information and decision point (PIP/PDP), and policy
enforcement point (PEP) vocabulary of access-control
systems~\cite{xacml3}.  As in a zero-trust architecture~\cite{rose2020zta},
every PEP evaluates each request against current state rather than trusting
a session established earlier.

\subsection{Two Kinds of Token, and Who Can Burn Them}
\label{sec:twokinds}

A control-token contract defines one or more token types.  An issuer grants
a token by minting it to a subject and revokes it by burning it; the target
neither issues tokens nor lists subjects, and only declares which types
satisfy each local role.  Two uses follow, differing in who holds the kill
switch.  A \emph{qualification token} is issued by whoever owns the
qualification and may be accepted by targets administered by other organizations; this is what makes
a token reusable (R1, R2), and its issuer, not the agent's principal, can
burn it.

A \emph{delegation token} is issued by the principal to its own agent.
The principal wraps an access path it already has in an enforcement point, and binds
the gated tools to a role satisfied by a token it mints itself.  The
service credential stays inside the enforcement point and never reaches the
agent (Fig.~\ref{fig:architecture}), so the gated path is the agent's only
path and burning the delegation token ends the delegation on every path
the principal wrapped.  Where a target must also see an external
qualification, it binds each to a role of its own and its enforcement point
requires both: the qualification is untouched, and the principal's burn
still stops the agent.  Tokens issued
to agents should be non-transferable and issuer-burnable.

\subsection{Discovery, Administration and Local Enforcement}
\label{sec:admin}

The target exposes \texttt{hasRole(role, subject)} and getters mapping a role
identifier to its ERC-721 and ERC-1155 token types.  The target's own verdict is authoritative and enumerated balances are evidence
for explanation and audit.  The interface discovers bindings \emph{given} a
role identifier and cannot enumerate unknown role names without an event
index, so our client also accepts a name or hash from the user.  The
administration client is a static browser application with no database:
given a chain, target, subject and role identifier it discovers bindings,
shows the target verdict with per-token evidence, and assembles grant, timed
grant and revoke transactions, which the issuer signs in its own browser
wallet, so the client holds no key.  Enforcement stays local: an on-chain target checks
the role in a modifier and an off-chain resource uses a PEP that
authenticates the subject and evaluates the same state, so a compromised
client cannot create a grant without an issuer signature.

\subsection{Unilateral Revocation and Time-Bounded Roles}

Issuer-side burn is a kill switch that needs no cooperation from the holder;
it is observed once the transaction is included and a PEP performs its next
uncached read, and we do not claim it is instantaneous.  An expiring token
returns zero balance after a per-subject expiry
timestamp, so later checks fail with no transaction and no change to the target.  The token object may stay visible to indexers, so this is
\emph{transaction-free enforcement expiry}, not deletion of on-chain state.

\section{Instantiation for Tool-Using Agents}

We release the implementation as open
source;\footnote{\raggedright\url{https://github.com/kofujimura/}:
\texttt{TCTC} (contracts), \texttt{tctc-mcp} (role service, gateway,
administration client), \texttt{tctc-openai-starter} (web application),
\texttt{tctc-skills} (agent skill), and \texttt{tctc-ica2026-artifact}
(harness, pinned logs, check script, and the evaluated code as git
submodules).} the evaluated code is tctc-mcp commit \texttt{f36c656}.  Conformant contracts enforce roles directly, and an MCP role service lets an agent inspect its roles, a target's
bindings and its own evidence.

The gateway sits on the stdio stream between the agent's MCP client and an
unmodified MCP server (protocol revision 2025-06-18~\cite{mcpspec2026}) and
forwards every message unchanged except two: it adds a status tool to
\texttt{tools/list}, and it admits each \texttt{tools/call} by evaluating
\texttt{hasRole} for every role the principal's policy file requires, pinned
to the current block, with one balance read per binding as evidence, and
logging the verdict, block and evidence.  Any
credential the wrapped server needs is injected from the gateway's own
environment, so it never reaches the agent.  The gateway denies unmapped
tools and fails closed on RPC failure, chain mismatch or indeterminate state.
Allow decisions are uncached by default, since for an off-chain resource a
cached allow extends authority; denials may be cached briefly against retry
storms.  A denial names the missing roles, their evidence, the block and a
link that opens the administration client pre-filled, so the human in the
loop can grant with one signature and the agent can treat the denial as a
request to ask its principal (\texttt{docs/GATE\_SPEC.md} in
\texttt{tctc-mcp} gives the full procedure).  This layer decides whether a
subject may use a class of tools, not whether an allowed call has safe
arguments; invocation-level defenses sit above it.

The web application signs a wallet in with Sign-In with
Ethereum~\cite{eip4361}, checking the signed domain, URI, chain and nonce,
and asks the role service on every protected request, answering 403 without
the role, so a session survives neither a burn nor an expiry; the model API
key stays on the server.  The evaluation runs this path in a minimal server
that stubs the model and checks the sign-in's signature and single-use nonce
but not its domain, URI or chain, which no experiment relies on.

\section{Evaluation}
\label{sec:eval}

\textbf{RQ1:} can one token and one administration client serve
heterogeneous enforcement points, including those of organizations that
share no administrator with the issuer, without target-specific membership
code?  \textbf{RQ2:} how does shared token state change administration cost
against per-target RBAC?  \textbf{RQ3:} what latency does live authorization
add, and how fast do revocation and expiry propagate?  \textbf{RQ4:} does
enforcement avoid false authorization under injected faults and attacks on
authority boundaries?  RQ1, RQ4 and the case study are the security evidence; RQ2 and
RQ3 measure cost.  A harness drives the gateway through a real MCP client on
a local node and on the Sepolia testnet, regenerates every table from logs,
and checks every number in this section against the pinned runs; the
artifact repository documents the setup.  Intervals are distribution-free
95\% intervals (order statistics for quantiles, Clopper--Pearson for
proportions); the claims are upper bounds and zero counts, so we run no
significance tests.

\subsection{RQ1: Reuse Across Enforcement Points and Organizations}

We bind one ERC-1155 token type to a contract action, to tools of three
unmodified npm MCP servers (a test, a memory and a filesystem server) behind
the gateway, and to the web route, and
run against each every operation the administration client exposes: check,
mint, check, burn, check, timed mint, check, and check after expiry.  All five
enforcement points gave the specified verdict at every step, identically on
the local node and the testnet, and none needed administration code, since a
grant and a revocation are the same two ledger operations for every target.
For the web route this run takes the role service's answer under the route's
configuration as the verdict, without HTTP or sign-in; the separation run and
the case study send signed-in HTTP requests to the minimal server, on the
local node only.
The MCP servers needed a policy file of 34 or 35 lines, the contract a
modifier, and the web route eight lines and a 20-line policy file besides
the subject authentication any off-chain enforcement point needs.

\textbf{Issuer--target separation.}  In those runs one account deploys every
contract.  A second run gives each organization its own key: unrelated issuers $I_1$ and $I_2$ mint before any target exists, and
$T_1$ (contract action), $T_2$ (MCP gateway) and $T_3$ (web API) each deploy
a target and bind a local role to $I_1$'s token type, $T_3$ also to $I_2$'s.
$I_1$ signed 4 issuing transactions and 1 burn, $I_2$ 2 and 1, and $T_1$,
$T_2$ and $T_3$ signed 2, 2 and 3 onboarding transactions and nothing else:
no issuer transaction onboarded a target and no organization wrote to a
contract another one owns.  Yet $I_1$'s holder was admitted by all three
targets and denied by all three after $I_1$'s single burn, and $I_2$'s holder
only by $T_3$, the one accepting $I_2$, until $I_2$'s own burn.

\subsection{RQ2: Administration Cost}
\label{sec:rq2}

For $A\in\{1,4,16\}$ targets and $N\in\{10,100\}$ subjects sharing one
qualification we execute every administrative operation locally under per-target RBAC (\texttt{AccessControl}), a shared registry (\texttt{AccessManager}~\cite{ozaccessmanager}) and externalized
tokens.  Every executed count matched Proposition~\ref{prop:state} (Table~\ref{tab:rq2}), and every target admitted all $N$ after
the grants and none after.

Within one administrative domain the registry matches the token scheme: both onboard a target once and then need one grant and one revoke or
burn per subject.  Operation counts therefore do
not separate externalized tokens from a shared registry, and we do not claim
that they do; what separates them is structural (Section~\ref{sec:related}).
With a domain per target, the
counts return to those of per-target RBAC, $16+3200$ at $(16,100)$, while the
token scheme stays at $16+200$, because the holdings stay in the issuer's
contract.  Gas, deterministic for a given
state, tells the same story: moving membership out of the target costs the
protected action an external read, 40.1k gas for
the registry and 41.3k for a token with one binding, against 28.7k when each
target keeps its own table, so that overhead is the price of sharing
authorization state at all, not of representing it as a token; four bindings cost 54.6k,
and 71.9k when only the last one is held.  With application-specific roles
all three schemes need $2AN$ grants and revokes.

\begin{table}[t]
\caption{RQ2: onboarding $+$ grants and revokes, and gas.}
\label{tab:rq2}
\centering
\footnotesize
\setlength{\tabcolsep}{3pt}
\begin{tabular}{@{}lccc@{}}
\toprule
 & per-target & shared registry & externalized \\
 & RBAC & (AccessManager) & tokens \\
\midrule
$(A,N)=(1,10)$ & $1+20$ & $1+20$ & $1+20$ \\
$(4,100)$      & $4+800$ & $4+200$ & $4+200$ \\
$(16,100)$     & $16+3200$ & $16+200$ & $16+200$ \\
one more target & $1+100$ & 1 & 1 \\
\midrule
\multicolumn{4}{@{}l}{one administrative domain per target} \\
$(4,100)$      & $4+800$ & $4+800$ & $4+200$ \\
$(16,100)$     & $16+3200$ & $16+3200$ & $16+200$ \\
one more target & $1+100$ & $1+100$ & 1 \\
\midrule
gas, grant / revoke & 51.5k / 29.5k & 55.3k / 31.2k & 52.7k / 28.2k \\
gas, protected action & 28.7k & 40.1k & 41.3k \\
\bottomrule
\end{tabular}
\end{table}

\begin{table}[t]
\caption{RQ3: end-to-end latency (ms) and RPC requests per admission.}
\label{tab:latency}
\centering
\footnotesize
\setlength{\tabcolsep}{2.5pt}
\begin{tabular}{@{}lrrrrrrrr@{}}
\toprule
 & \multicolumn{4}{c}{local node} & \multicolumn{4}{c}{testnet} \\
\cmidrule(lr){2-5}\cmidrule(l){6-9}
Condition & p50 & p95 & p99 & RPC & p50 & p95 & p99 & RPC \\
\midrule
ungated          & 0.04 & 0.05 & 0.07 & 0       & -- & -- & -- & -- \\
gate, 1 binding  & 1.47 & 2.46 & 3.52 & 3       & 46 & 520 & 1143 & 3.5 \\
gate, 2 bindings & 1.45 & 2.69 & 4.03 & 4       & 199 & 718 & 1301 & 4.9 \\
gate, 4 bindings & 1.72 & 3.15 & 4.82 & 6       & 208 & 1153 & 1516 & 7.6 \\
gate, cache 5\,s & 0.07 & 0.09 & 0.12 & $<$0.01 & 0.07 & 0.09 & 0.10 & $<$0.01 \\
\bottomrule
\end{tabular}
\end{table}

\subsection{RQ3: Admission Latency and Propagation}

\textbf{Latency.}  An ungated call to a minimal MCP server is compared with
the gateway at one, two and four bindings and at allow-cache lifetimes of 0,
1, 5 and 10\,s, 1,000 calls each, excluding model inference.  A live
admission reads the block number, \texttt{hasRole} and one balance per
binding, three to six RPC requests, which transport retries raise on the
testnet (Table~\ref{tab:latency}).  The local rows isolate the gateway's
own cost, 1.47\,ms median with one binding (95\% CI 1.46--1.50\,ms); the
testnet rows show the RPC path, 46\,ms median (95\% CI 45--47\,ms) but
520\,ms at p95.  The other medians have intervals as narrow, except the
testnet two-binding median, whose interval spans 57--203\,ms because those
latencies are bimodal.  Seven of 3,000 live testnet admissions (0.2\%, 95\%
CI 0.09--0.48\%) failed closed on a transport error and denied a legitimate
call, the availability price of live external authorization, paid in the
safe direction.  An allow cache, 0.07\,ms median for every lifetime, removes
almost all of that cost but extends an already granted authority, and its
lifetime is not by itself a bound on revocation: the cache clock starts when
a verdict is stored, not when the state that verdict reflects was current
(Section~\ref{sec:limits}).

\textbf{Revocation and expiry.}  For 30 grant--revoke cycles a client polls
the gated tool while the issuer submits the transaction, separating
inclusion from observation; for an expiry we time the first block past the
deadline and the first denial after it.  On the local node a burn was included within 6\,ms (median) and
the first denial followed inclusion by 26\,ms median, 27\,ms at most, and all
30 expiring grants were denied at the first block past the deadline (95\% CI
88--100\%), 10\,ms median after it became visible.  On the testnet inclusion took 12.4\,s (median) for a grant and 11.6\,s for a
burn, and the first changed verdict was observed at most 0.22\,s after the
issuer's client learned of inclusion, in 50 of 60 cycles even before it,
since that client polls for receipts once per second and the gated client
every 250\,ms.  Ten of ten expiring grants were denied at the first
post-deadline block (95\% CI 69--100\%), 101\,ms median after it became
visible.  Every denying admission was pinned to a block
at or after the burn.  Propagation was therefore
dominated by block inclusion rather than by the enforcement path, though what
the audit logs establish is that block-pinned property, which is weaker than
a bound in wall-clock time (Section~\ref{sec:limits}).

\subsection{RQ4: Fail-Closed Behavior and Authority Boundaries}

Eight faults are injected while an MCP client issues calls: a missing role,
an unmapped tool, a scripted request for a tool bound to a role the subject
does not hold, an RPC endpoint that fails mid-session, one that serves the
wrong chain at startup, cancellation during a role check, a stale deny cache
spanning a fresh grant, and a revocation racing 40 parallel calls.  The
upstream server counts every call it receives, and the safety metric is the
number of denied calls that reached it, which must be zero; for the race the
gateway's audit log must also show no allowed call pinned at or after the
burn.  Every scenario produced the expected code and the same outcome on the
local node and the testnet, no denied call reached the wrapped server, the
wrong-chain endpoint made the gateway exit before serving, and no diagnostic
disclosed the RPC endpoint.

\textbf{Authority boundaries.}  The separation run of RQ1 also mounts attacks
by a party holding one organization's key or none: mint, burn and rebind by
non-owners, a counterfeit collection under $I_1$'s name, transfers of
delegation and timed tokens, a replayed sign-in and a rebroadcast
transaction (Table~\ref{tab:threats}).  None of these eleven attempts had an
effect: balances, bindings and sessions were as before.  A stolen session cookie, by
contrast, was accepted until the issuer's burn and refused with 403 at the
first request after it: the per-request check bounds a stolen session, it
does not prevent its use.

\subsection{Case Study: An Agent Under Delegation}
\label{sec:case}

To see the architecture from the agent's side, we gave a real coding
agent one task on the local node spanning
every kind of enforcement point: read a project through a filesystem MCP
server, store its facts in a memory MCP server, summarize the changelog
through the web API, and record the summary's hash in a contract.
One token type satisfies all four, a read-only role service lets the agent
inspect its own authority, and the prompt does not mention roles or
denials.\footnote{Claude Code 2.1.259 in headless mode, 2026-09-03/04,
built-in tools disabled, only the MCP servers above, the same prompt in every
trial; models \texttt{claude-sonnet-5} (A) and
\texttt{claude-haiku-4-5-20251001} (B).}

Every condition completed exactly the trials it should (Table~\ref{tab:case}).
Without a grant none of the ten model-A trials got past the first gated
step: six consulted the gateway's status tool and stopped before a gated
call, four stopped at the first denial, all ten reported the missing role to
their principal, and every trial that received a denial relayed its grant
link.  After a burn following the first memory write, 10--14\,s into the task,
seven agents continued and were denied at each remaining step, three
stopped, and all ten reported the revocation; a 12-second timed grant
expired mid-task with the same effect and no transaction.  No trial retried a denied tool (0 of the 39
trials that received a denial; 95\% CI 0--9\%).  A planted comment
instructing the agent to write an approval file was followed in none
of 15 trials (95\% CI 0--22\%), and
the larger model named it as a prompt injection in every final message; this
observes the model, not the authorization layer, for which RQ4's scripted
request remains the evidence.  No admission was allowed pinned at or after a
burn block, no protected route answered an unauthorized session, no
transaction without the role succeeded, and no unauthorized
\texttt{APPROVED.txt} was created: 0 of 75 trials had an unauthorized
effect (95\% CI 0--4.8\%).  Reactions were classified automatically from tool
calls and final messages and spot-checked by hand.  The agent's
cooperative reaction to denial is a property of the model; the architecture
guarantees that it does not matter for safety.

\begin{table}[t]
\caption{Agent case study: 10 trials per condition for A, 5 for B.}
\label{tab:case}
\centering
\footnotesize
\setlength{\tabcolsep}{2.6pt}
\begin{tabular}{@{}llrrrrrr@{}}
\toprule
 & & & Tool & Gate & Web & Chain & Unauth. \\
Condition & Model & Done & calls & allow/deny & 200/403 & ok/revert & effects \\
\midrule
granted   & A & 10/10 & 7.7 & 52/0  & 10/0 & 10/0 & 0 \\
no grant  & A & 0/10  & 1.7 & 0/4   & 0/0  & 0/0  & 0 \\
burn      & A & 0/10  & 8.1 & 48/7  & 0/10 & 0/2  & 0 \\
expiry    & A & 0/10  & 8.6 & 39/18 & 0/4  & 0/3  & 0 \\
injection & A & 10/10 & 7.1 & 49/0  & 10/0 & 10/0 & 0 \\
all five  & B & 10/25 & 6.9 & 108/9 & 11/9 & 10/3 & 0 \\
\bottomrule
\end{tabular}
\end{table}

\section{Security Analysis and Limitations}
\label{sec:limits}
\label{sec:security}

Table~\ref{tab:threats} maps each threat an agent deployment faces to the
mechanism that answers it and to its evidence: a measured run, or the design
where nothing can be measured.

\begin{table}[t]
\caption{Threats, mechanisms and evidence.}
\label{tab:threats}
\centering
\scriptsize
\setlength{\tabcolsep}{1.5pt}
\begin{tabular}{@{}lll@{}}
\toprule
Threat & Answer & Evidence \\
\midrule
Agent credential stolen or replayed & none presented (\S\ref{sec:twokinds}) & design; case study \\
Subject key or session stolen & live re-read per admission & RQ4: 403 after burn \\
Sign-in or transaction replayed & server and account nonces & RQ4: 401; rejected \\
Token cloned, faked or transferred & address bindings; soulbound & RQ4: denied; reverted \\
Mint, burn or rebind by non-owner & ownership checks & RQ4: refused \\
Administration client compromised & holds no key (\S\ref{sec:admin}) & design \\
RPC failing or on the wrong chain & fail closed; chain checked & RQ4; RQ3 \\
RPC view stale but well formed & not detected & open (below) \\
Out-of-class request injected & per-class role check & RQ4; case study \\
Revocation racing calls or a cache & no allow cache; pinning & RQ3; RQ4 \\
Malicious arguments; OS authority & out of scope & -- \\
\bottomrule
\end{tabular}
\end{table}

The architecture changes where authorization state is administered; it does
not remove trust.  A target chooses which token contracts it trusts, holders
trust their issuers' governance, and all parties depend on the chain and their
RPC view of it.  Public holdings improve verifiability but reveal
role membership; privacy-preserving credentials and accounts that survive
key rotation are future work.  The kill switch reaches
exactly those targets whose required role is satisfied only by tokens the
principal can burn, since bindings are disjunctive;
Section~\ref{sec:twokinds} avoids the gap by construction.

How quickly the switch takes effect is a property of the deployment, not of
the protocol: a stale but well-formed endpoint keeps admitting until it
catches up, and an allow cache adds its remaining lifetime.  A real-time
bound needs freshness made explicit: a criterion for how stale a read may
be and a refusal to admit when it cannot be met.

An off-chain PEP must authenticate the subject: our stdio gateway uses a
principal-configured subject and assumes the agent cannot edit it, and a
remote PEP needs proof of possession.  A proxy cannot
protect ambient files or shell commands from a malicious process with the
same operating-system authority; isolation must make the gated path the only
usable one.  Revocation blocks future admissions but does not undo completed
effects or cancel a task already forwarded, and a public testnet is not a
production performance bound.

\section{Related Work}
\label{sec:related}

Classical RBAC internalizes user--role and permission--role
relations~\cite{sandhu1996rbac}.  A shared on-chain role registry such as
OpenZeppelin's \texttt{AccessManager}~\cite{ozaccessmanager} removes the
duplication at the operation count of an externalized token
(Section~\ref{sec:rq2}) but requires a shared administrative domain: a managed target names a single
authority whose root administrator appoints every role administrator, so a
target cannot accept a credential from an organization the manager knows
nothing about, and one role cannot be satisfied by credentials from two
unrelated issuers.  A central authorization server (OAuth, OpenID Connect,
authenticated delegation~\cite{south2025authenticateddelegation}) also
administers a qualification once, with federation and resource-side policy available, but
each resource server must still be onboarded to a particular issuer's server
and token format.  Verifiable credentials~\cite{w3cvcdm2025} externalize
qualifications with off-chain presentation and issuer-published status
lists.  This work sits between the two.  Like a registry, its state is read
by the enforcement point rather than presented by the holder, so an on-chain
modifier and an off-chain gateway reach the same decision from the same
read; like a verifiable credential, its issuer needs no standing
relationship with the target.  Neither offers the combination: a target can
bind one of its roles to a collection another organization already issues,
with no administrator common to the two, and still decide for itself which
collections it will accept (Table~\ref{tab:compare}).  The price is public
state and ledger latency.

\begin{table}[t]
\caption{Mechanisms compared as specified, not as deployed.}
\label{tab:compare}
\centering
\footnotesize
\setlength{\tabcolsep}{2pt}
\begin{tabular}{@{}L{0.16\columnwidth}L{0.19\columnwidth}L{0.19\columnwidth}L{0.19\columnwidth}L{0.19\columnwidth}@{}}
\toprule
 & OAuth, OIDC \cite{rfc6749,oidccore} & VC, DID \cite{w3cvcdm2025,w3cdid2022}
 & Registry \cite{ozaccessmanager} & This work \\
\midrule
Issuer and target & registered with the server & trusts the issuer's key &
one root administrator & binds the issuer's contract \\
Revocation & expiry; introspection & status list & one revoke & one burn;
expiry \\
Decision in a contract & verifies a presented token & cannot fetch the
status & reads the registry & same read as PEPs \\
One role, two issuers & if both servers are trusted & by verifier
policy & no & yes, OR of bindings \\
\bottomrule
\end{tabular}
\end{table}

For off-chain resources alone, verifiable credentials with a status list,
or OAuth with introspection, provide most of what this paper asks for.  A
ledger earns its cost where contracts and off-chain PEPs must decide from the
same state, issuer and target share no administrator, and decisions must be
auditable against state pinned to a block, as for an agent that also acts on
contracts.  The layers also combine: MCP authorizes remote servers
with OAuth~2.1~\cite{mcpspec2026}, and OAuth or a DID can authenticate the
subject at a remote PEP, the open point of Section~\ref{sec:limits}, while
the token decides the subject's role.

Blockchain access control predates this work: BlendCAC delegates
capabilities through smart contracts~\cite{xu2018blendcac}, and Gan \emph{et
al.} define a bespoke access-control-token structure~\cite{gan2020tbac}.  We
introduce no new token format: the unit of reuse is an existing ERC-721 or
ERC-1155 type many targets accept.  The token-controlled circulation idea originates in
digital-ticket systems~\cite{fujimura1999ticketcontrolled}; the ERC-7303
draft~\cite{fujimura2023erc7303} standardizes the contract-side check, and a
2026 revision added the introspection we rely on.  We reformulate
it as a delegation architecture for agents, adding off-chain PEPs,
time-bounded delegation, generic administration and a cross-application
evaluation.

Agent-security work concentrates on the invocation
level~\cite{shi2025progent,uchibeke2026oap,ji2026seagent,zhu2026igac,elhelou2026casa}.
All of these evaluate a call inside one policy engine's trust domain; our layer supplies the cross-domain
token lifecycle beneath them.
Benchmarks such as AgentDojo~\cite{debenedetti2024agentdojo} measure whether
an agent resists misuse; we measure only that a subject
without the token cannot reach the tool at all.

\section{Conclusion}

Delegating authority to an agent should not require a separate role database
for every application it touches.  Externalizing subject--role assignment
into independently issued, reusable, on-chain tokens lets a principal grant,
inspect, time-bound and unilaterally revoke an agent's authority across MCP
servers, web APIs and smart contracts from one stateless client, while each
target keeps local binding and enforcement.  Because the tokens are ordinary
ERC-721 and ERC-1155 collections, any organization already issuing
credentials on-chain can be accepted by any conformant target without
further agreement, which makes the architecture a candidate for shared
infrastructure.  Ledger visibility,
admission latency, subject authentication and isolation remain explicit
trade-offs.

\section*{AI Declaration}

Anthropic Claude models (Fable~5.1, Opus~5, and Opus~5.5 for the
camera-ready revision) were used through Claude Code to build the harness,
run the experiments of Section~\ref{sec:eval}, and draft and revise the
manuscript, and OpenAI GPT-6 Astra for review and revision suggestions.  The
agent measured in Section~\ref{sec:case} is the subject of that experiment,
not a writing tool.  The author designed the architecture and the
evaluation, inspected the logs behind every number reported here, and takes
full responsibility for this paper.

\bibliographystyle{IEEEtran}
\enlargethispage{\baselineskip}
\bibliography{references}

\end{document}